\documentclass[letterpaper]{article}
\usepackage[preprint]{aaai2027}
\usepackage[hyphens]{url}
\usepackage{graphicx}
\usepackage{natbib}
\usepackage{caption}
\usepackage{amsmath,amssymb,booktabs}
\pdfglyphtounicode{space}{0020}
\AtBeginDocument{\pdfinterwordspaceon}
\newcommand{\publiclink}[2]{\leavevmode\pdfstartlink attr {/Border [0 0 0]}
  user {/Subtype /Link /A << /S /URI /URI (#1) >>}#2\pdfendlink}
\newcommand{\code}[1]{\texttt{#1}}
\title{Testing Agent Updates Against Saved Checkpoints:\\
Detecting and Repairing Misassigned Results}
\author{Jeffrey Zhou \quad K. Mani Chandy}
\affiliations{California Institute of Technology}
\makeatletter
\newcommand{\ps@workshop}{%
  \ps@empty
  \def\@oddfoot{\hfil{\small\itshape\color[gray]{0.25}%
    \publiclink{https://trust4rsi-agent.github.io/AAAI2027/}{AAAI 2027 Workshop on Trustworthy Evolution of AI Agents (Trust4RSI-Agent)}}\hfil}%
  \let\@evenfoot\@oddfoot}
\makeatother
\begin{document}
\maketitle
\thispagestyle{workshop}

\begin{abstract}
An agent update can pass fresh-start tests yet attach saved research to the wrong request when an interrupted workflow resumes. We investigate this failure using native LangGraph checkpoints, two research applications, and fixed model and service responses. In Open Deep Research, changing dispatch order preserves fresh behavior but misassigns research during partial recovery. The parent attaches valid tool-call identifiers after recovering the wrong child results, so checking those identifiers misses the error. Across five dispatch reorderings and six partial-completion patterns in one three-topic workflow, all 30 continuations produce incorrect associations. A small repair exposes the research topic already stored in each child checkpoint, validates the returned topics, and assembles results by topic before assigning caller identifiers. For unique, unchanged topics, it restores the correct associations and downstream inputs in all 30 cases without repeating completed work or rewriting old checkpoints. Tests of three published workflow patterns further distinguish misassociation from reordered model inputs and repeated execution. The results show how update tests can detect errors hidden by successful completion, and when existing checkpoint provenance is sufficient to repair them.
\end{abstract}

\section{Introduction}
\begin{figure*}[t]
\centering
\includegraphics[width=\textwidth]{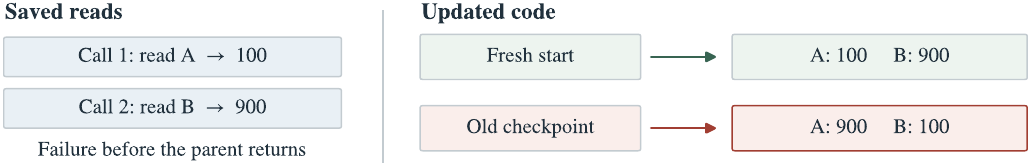}
\caption{The published repeated-request pattern with fixed responses A:100 and B:900. Launching B before A, then collecting A before B, preserves fresh output but swaps saved results on cross-version resume. Neither completed read executes again.}
\label{fig:example}
\end{figure*}

Consider an agent that reads records A and B before preparing a report. Both reads finish and are saved, but the process fails before their parent step returns. A developer changes the code to launch B before A, then restores the original order when collecting results. Both versions return the same values from a fresh start. On recovery, however, the new call for B can receive A's saved result, and the new call for A can receive B's. Figure~\ref{fig:example} shows this behavior in a published workflow pattern.

Long-running agents may remain interrupted while their application is updated. LangGraph applies current graph code to saved executions, and its documentation warns that changing task-call order can replay a cached value against a different call \citep{langgraph-compat}. An update therefore needs to preserve both new executions and work already in progress. We ask how this restriction affects complete agent workflows: \emph{when an update passes fresh-run tests, which properties of an older execution survive when it resumes?}

Looking only at the final answer can miss useful distinctions. A saved result may retain its identity but appear in a different position in the next model prompt. Another workflow may regenerate completed work and still produce the same answer. These outcomes imply different actions for a developer. A changed association can corrupt a downstream decision, a changed prompt needs separate evaluation, and repeated work may waste resources or repeat an external effect if the task is not idempotent.

The release decision is whether an existing execution can safely move to the updated code or must finish under its original version. A tool result must still answer the request it is attached to. Otherwise, a well-formed message can carry the wrong evidence into a decision without triggering an execution error.

For agents that evolve while earlier executions remain unfinished, update testing must also cover the runtime's saved state. We examine this requirement for orchestration changes that pass fresh-run tests but misassign recovered results.

We compare original and updated application code on fresh and saved executions, holding the framework and external responses fixed. Two research applications, three published LangGraph patterns, and a 60-cell diagnostic matrix expose both failed and preserved continuations.

Our main finding is that nested research can resume with the wrong content under valid tool-call identifiers. In Open Deep Research, the caller attaches those identifiers after a child has resumed with another topic's saved state. We trace this failure through native result assembly and test a repair that retains the child's saved topic through that boundary. Across 30 reordered continuations, the repair restores the expected associations and model inputs without repeating completed work. The diagnostic cases then distinguish this failure from reordered inputs and repeated execution, which require different checks.

\section{What Must an Update Preserve?}
LangGraph runs an agent as a workflow of steps that exchange state. In its graph API, a \emph{node} is one such step, and a \emph{subgraph} is a nested workflow called by a parent. In its task API, a \emph{task} is a function whose completed result can be saved and reused. Launching a task returns a \emph{handle} through which the caller later obtains its result. A \emph{checkpoint} records progress for recovery, including saved values and pending work. Recovery therefore involves deciding which old values belong to the calls made by the code now running.

\subsection{Fresh execution and saved progress}
We first run the original and updated workflows from scratch on identical inputs and check their outputs and recorded application effects. We then create a checkpoint under the original code and resume separate copies under the original and updated code. A difference between these two continuations reveals what the update changes when saved work is present.

\begin{figure}[t]
\centering
\includegraphics[width=\columnwidth]{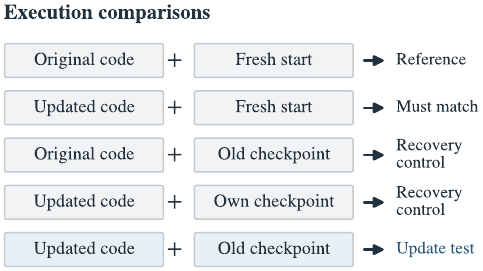}
\caption{Fresh runs check behavioral equivalence. Original-code and own-checkpoint resumes control for ordinary recovery. The final row tests the update against saved progress.}
\label{fig:design}
\end{figure}

We also let the updated workflow create and resume its own checkpoint. This distinguishes incompatibility with an older checkpoint from a recovery problem in the updated workflow itself. Figure~\ref{fig:design} shows these comparisons. Each uses the same fixed inputs and external responses, so the observed differences come from execution and reuse of saved state on those fixtures.

\subsection{Four observations}
We record four properties separately. \emph{Result association} asks whether a value remains attached to the request, tool-call identifier, or report section that produced it. \emph{Consumer input} records the ordered values supplied to the next model or deterministic consumer. \emph{Executed work} counts task bodies or external-boundary functions that actually run, including those completed before interruption. \emph{Final output} compares the returned data and any local test ledger.

We hold the model's next response fixed and record its actual input separately. This makes changes in orchestration observable without variation in generated text. It also means that a changed input is evidence of a changed continuation, while its effect on a live model's answer remains unmeasured.

\subsection{The mechanisms being compared}
For the tested task API, the runtime matches saved results using the task name and invocation position. Changing an argument does not give a repeated task a new result identity. Reordering calls to the same task can therefore associate a cached value with a different request. Changing a task name can instead prevent a match and cause the body to execute again.

An identity saved with a result can help the next step recover the intended association. Examples include a \code{ToolMessage} carrying its \code{tool\_call\_id}, or a research section carrying its section number. This protection depends on retaining the identity of the work that produced the value. Assigning the current caller's identity after a result has been recovered can instead give the wrong value a plausible label, as the application study shows.

\section{Experimental Design}
\subsection{Fixed responses and saved state}
The diagnostic experiments use Python 3.12, LangGraph 1.2.16, langgraph-checkpoint 4.3.1, langgraph-checkpoint-sqlite 3.1.2, and langchain-core 1.7.6. They execute framework code and checkpoint persistence. Model completions and network responses are deterministic fixtures. Workers disable tracing and network connections. No hosted or local model inference is performed.

Each continuation runs in a new process against a separate copy of the saved SQLite state. Source checkpoints are retained and checked for changes. The diagnostic cases inject exceptions at declared boundaries and close the database before copying it. The application study additionally uses native graph interrupts and one process-exit condition after a selected child has persisted its result. For that condition, we compare decoded checkpoints and pending writes, because SQLite write-ahead-log recovery can change the main file's bytes without changing its saved state.

The study is exploratory. The diagnostic matrix was developed after reproducing the documented positional mechanism. Source patterns were chosen to represent different result shapes, not to estimate their prevalence. Application selection and edits were recorded before their extension runs. The repair extension was selected after the initial application results, with its grid and checks fixed before execution. All outcomes, including preserved and rejected continuations, are retained.

\subsection{Three published patterns}

We use pinned source versions of the repeated-request example in the durable-execution guide, the Functional API ReAct example, and the parallel joke/story/poem workflow \citep{langgraph-durable,langgraph-react,langgraph-parallel}. They respectively return plain response strings, full tool messages, and values from separately named tasks.

The common edit reverses the launch order of independent work, then restores the original order of the handles used to collect its results. Thus, fresh original and edited versions supply the same values in the same order on our fixtures. The failure occurs after the relevant tasks finish but before the parent step commits its result.

Reversal probes a scheduling change that preserves logical result order. Holding task inputs and the consumer fixed isolates whether saved values follow invocation position. This is a selected intervention, not a change taken from a production incident.

We replace network calls and model responses with fixed values, attach SQLite persistence, and insert a failure point. The request example's declared state key is corrected from \code{result} to \code{results} in every condition. Stable message identifiers remove irrelevant UUID differences in the ReAct comparison. Its deterministic consumer joins by tool-call identifier. A local ledger pairs the request example's URL and result arrays. Both consumers are added test instrumentation.

\subsection{Edits, interruption points, and identity checks}
We extend the repeated-request pattern to three distinct URLs with fixed scores 90, 10, and 40. A local consumer records URL/result associations and selects scores of 80 or more. The correct decision selects only the first URL. If a high score is assigned to another URL, the decision changes, making the association error directly observable.

Ten variants cover unchanged code, a comment, local-variable renaming, extraction of an undecorated helper, reversed dispatch, rotated dispatch, serial waiting, reversed waiting with unchanged dispatch, insertion of an unused read, and renaming the decorated task. The unused read returns a fourth score of zero. It preserves the final output and ledger but deliberately adds work, so it is not equivalent at the full operation-trace level.

Three selected interruption conditions retain no completed reads, only A, or all three original reads. The partial condition is enforced by allowing A to return while other reads raise. It is a fixed saved set, not a sample of random failure timing. Crossing ten variants, three saved sets, and two result-handling policies gives 60 cells, including control variants.

The first policy returns plain strings. The second records \code{(request\_url, body)} from checkpoint creation onward. Its consumer validates that the returned identities are unique and exactly match the requested set, then reconstructs the original URL order. This comparison changes both the returned representation and the consumer. It cannot retrofit identities into an already untagged checkpoint and assumes unique request URLs in this fixture.

Every variant has a fresh-run and an own-version recovery check. Two own-version insertion cases in the partial condition stop at the inserted read before A finishes, so their saved progress differs from the old checkpoint. We retain those controls as recovery checks, but do not treat them as progress-matched comparisons. The principal reverse and rotate results do not use these cases.

Finally, for every result policy and saved set, we resume the old checkpoint under its original code. This implements the version-routing baseline, which repeats the original-code recovery comparison as a deployment policy. It is allowed to finish work that had not completed before interruption.

\begin{figure*}[t]
\centering
\includegraphics[width=\textwidth]{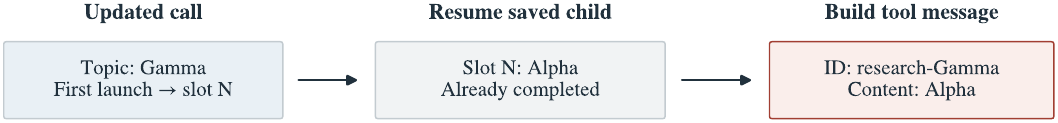}
\caption{How the wrong research receives a valid caller ID in Open Deep Research. The first updated call requests Gamma but reuses Alpha's completed child state at $N$. The caller attaches \code{research-Gamma} only after Alpha's content returns.}
\label{fig:reuse}
\end{figure*}

\subsection{Application cases}
We select two applications before the extension runs: the official Open Deep Research application \citep{open-deep-research}, which uses StateGraph nodes and nested researcher graphs, and a third-party report writer \citep{reportwriter}, which uses Functional API tasks. Both generate research reports, but save progress at different execution boundaries. We retain their orchestration functions, schemas, prompt templates, and exercised utility logic while supplying fixed model and search responses. In the main comparison, the application edit reverses independent dispatch and restores logical result order before consumption. Source pins and adaptation checks are included in the artifact.

The official application's supervisor launches three researcher subgraphs, for topics Alpha, Beta, and Gamma. Each searches for evidence and compresses it into a research summary. The supervisor then pairs the returned summaries with its tool-call IDs. We interrupt immediately before and after this dispatch node, and at a partial point inside it. At the partial point, all three searches have finished, but only Alpha's compression response has completed. The harness withholds Beta and Gamma's responses, confirms that Alpha's completed state is saved, and exits with \code{os.\_exit(70)}. Both versions stop with Alpha completed. Each condition has original-code, updated-code, own-version, and routed resumes, with shared fresh controls.

Compression fixtures select their response from the research topic in the actual input messages and include that topic and the supplied search evidence. Search fixtures are keyed to query content. Neither selects research by invocation position. The supervisor emits fixed initial research calls and a completion response after receiving tool messages. The final report response is also fixed.

This application executes on LangGraph 1.2.16, satisfying its declared minimum of 0.5.4. The graph is compiled with the native SQLite saver. Input comparisons retain message content, order, tool calls, and tool-call IDs, while excluding generated transport IDs and metadata. The initial application comparison uses 20 workers.

Eight further executions test a practical two-job concurrency limit using \code{asyncio.Semaphore(2)}. They retain all requests, collection order, the same partial saved progress, and all five comparison types. Entry/exit logs measure child concurrency. This exploratory extension was selected after the dispatch study.

The report writer carries section number, name, content, and sources in native \code{Section} objects. Its original tasks, human-feedback interrupt, formatting, and report compiler execute with fixed external responses. A failure at the final writer leaves three research sections completed. We replace the deployment's in-memory saver with native SQLite and run eight workers on LangGraph 0.2.76, checkpoint 2.1.2, SQLite integration 2.0.11, and langchain-core 0.3.86. These satisfy the application's declared orchestration ranges. External provider SDKs are not exercised because their responses are supplied by the fixtures.

\subsection{Repairing the nested application}
Open Deep Research already stores \code{research\_topic} inside each researcher checkpoint, but its child output schema exposes only compressed research and raw notes. Our repair adds the existing topic field to that output schema. Before assembling tool messages, the parent checks that requested and returned topics are nonempty, unique, and have exactly the same set. It then indexes the complete returned objects by topic and retrieves them in the original request order. Both compressed research and raw notes therefore follow their saved topic. The check uses structured state, without interpreting generated text or rewriting a checkpoint.

An invalid set raises a dedicated identity error. The upstream supervisor normally catches all research exceptions and ends the research phase, so the repair explicitly propagates this error rather than allowing that fallback to conceal a failed check. Successful repair requires a complete set of results with unique, unchanged, truthful topics. A repeated topic or a changed request set requires a different identity or an explicit migration decision.

We test all six dispatch permutations against all six nonempty proper subsets of completed children: three subsets with one completed child and three with two. All children have saved their topics and completed search, so recovery returns one result per original topic even when compression is unfinished. Cross-version seeds use the original dispatch and unmodified output schema. Each dispatch order resumes each old checkpoint once without and once with the repair. Controls comprise 12 fresh runs, six original-code resumes included in that grid, and 30 separately seeded own-version resumes without the repair. Four further continuations inject missing, duplicated, unexpected, or empty returned topics to test rejection before downstream consumption. In total, this extension uses 154 workers, including 36 checkpoint-creation processes.

\section{Results}
\subsection{Application behavior depends on saved progress}
In Open Deep Research, the update preserves research associations, raw notes, and subsequent model inputs when applied before dispatch or after the parent node finishes. During partial recovery, tool-call \code{research-Alpha} receives Gamma's content, and \code{research-Gamma} receives Alpha's content. Beta remains correct. These associations reach the next supervisor call and change both the raw notes and the final writer's input.

The original-code, own-version, and original-version-routing controls all preserve the expected associations. Every partial resume completes two remaining compression responses, one supervisor response, and one final response, with no new search or tool call. Thus, the association error occurs with the same amount of remaining work. Fresh original and edited runs also have identical collections of model, search, and tool inputs and outputs, allowing for launch order. Integrity checks confirm that the saved checkpoint contents and pending writes remain intact in the source databases after copying and resumption.

The native supervisor creates a \code{ToolMessage} by pairing a returned subgraph result with the caller's tool-call ID. Figure~\ref{fig:reuse} uses $N$ for the first saved child namespace and $N\texttt{|2}$ for the third. Alpha's completed state is stored at $N$. The update launches Gamma first, so this call reuses $N$ and receives Alpha's research. The old Gamma child at $N\texttt{|2}$ finishes its pending compression and supplies that content to the new Alpha call. The fixture responds to the child's retained topic, after which the caller attaches its current ID. Before dispatch there is no child state to reuse. After the parent finishes, the assembled results are already saved.

The report writer exhibits a narrower difference. Section number, name, content, and sources remain correctly associated, and no completed research or search call repeats. Its final-section writer receives sections in order 4, 3, 2 rather than 2, 3, 4 as prompt context. After that writer returns, the report compiler sorts the completed sections by their recorded number. Both fresh versions and all same-version or routed resumes supply the original prompt order.

Both applications return the same final report because the final model response is fixed. Their changed associations and prompts are visible in the recorded model inputs, even though they are absent from the final-output comparison.

The concurrency limit reduces peak active children from three to two while preserving fresh behavior, caller associations, and downstream inputs in every continuation, with no repeated search or tool call. Reducing parallelism alone therefore preserves this saved state, whereas changing which request occupies a saved child position does not.

\subsection{Recovering results by saved topic}
All 30 reordered continuations in the application grid misassign research without the repair. The six unchanged-dispatch continuations preserve it. With the repair, all 36 continuations match the original fresh run in caller/content associations, ordered supervisor and final-writer inputs, raw notes, and final output. All fresh and own-version controls also match. Table~\ref{tab:applications} places this result alongside the other application cases.

The repair completes only the work left unfinished at the checkpoint. Each resume performs two compression responses when one child was complete, or one when two were complete, followed by one supervisor and one final-writer response. No search or tool call repeats. Read-only checks confirm that the copied source checkpoints retain their original values and pending writes. All four malformed-topic continuations raise the identity error before a downstream supervisor or final-writer call.

This result differs from the diagnostic URL repair below. Those cases must save a tagged result from the outset. Here, the required topic is already present in the old child state but omitted from its returned view. Exposing that field lets the updated parent recover the association from an existing checkpoint. It works because the saved topic describes the child that actually produced the research, whereas the current caller ID describes the request that happened to retrieve it.

\begin{table}[t]
\caption{Cross-version application outcomes. The repair grid includes 30 reordered continuations and six unchanged-dispatch controls. No case below repeats a completed search or tool call.}
\label{tab:applications}
\centering\small
\setlength{\tabcolsep}{3pt}
\begin{tabular}{@{}p{.48\columnwidth}p{.23\columnwidth}p{.23\columnwidth}@{}}
\toprule
Application and saved point & Association & Model input\\
\midrule
Open Deep Research & & \\
\quad Before dispatch & Preserved & Same\\
\quad Partial, reordered (30) & Wrong & Changed\\
\quad Partial, repaired (36) & Preserved & Same\\
\quad Parent results saved & Preserved & Same\\
\quad Partial, concurrency cap & Preserved & Same\\
Report writer, research saved & Preserved & Reordered\\
\bottomrule
\end{tabular}
\end{table}

\subsection{One edit, three continuation outcomes}
All three published patterns pass the fresh-run and own-version continuation checks. Table~\ref{tab:patterns} shows the cross-version outcomes.

The repeated-request pattern returns B's body in A's result position and A's body in B's position. The continuation completes without an error and without repeating either completed read. The local ledger therefore records the wrong associations. A comment-only edit and original-version routing preserve the exact output.

The ReAct pattern retains each message's \code{tool\_call\_id} and body. Its consumer can recover the correct A/B mapping, but the ordered message history changes. Sorting tool messages into the original call order restores the exact history. The separately named parallel tasks also retain the correct final output. Two moved tasks, joke and poem, execute again, while the middle story task is reused. The unchanged resume executes none of them again.

\begin{table}[t]
\caption{Dispatch reversal in three published patterns. Association is judged at the consumer. Repeats count completed task bodies executed again.}
\label{tab:patterns}
\centering\small
\setlength{\tabcolsep}{3pt}
\begin{tabular}{@{}p{.27\columnwidth}p{.25\columnwidth}p{.25\columnwidth}r@{}}
\toprule
Pattern & Association & Consumer order & Repeats\\
\midrule
Plain requests & Wrong & Changed & 0\\
ReAct messages & Preserved & Changed & 0\\
Named tasks & Preserved & Preserved & 2\\
\bottomrule
\end{tabular}
\end{table}

\begin{figure*}[t]
\centering
\includegraphics[width=\textwidth]{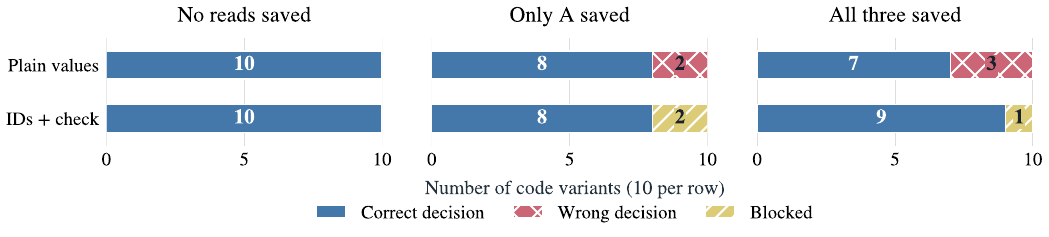}
\caption{Decision outcomes for ten code variants at each saved state. IDs + check stores and validates request identity. Counts describe the designed test grid, not deployment failure rates.}
\label{fig:outcomes}
\end{figure*}

\subsection{Saved progress determines the effect}
All 60 diagnostic cases pass fresh-output and own-checkpoint recovery checks. Of the 60 resumes under updated code, 52 complete with the expected decision, five complete with an incorrect decision, and three are rejected by identity validation. These are counts over a designed matrix, not an estimate of failure rates in deployed agents.

Figure~\ref{fig:outcomes} summarizes decision and validation outcomes by saved progress, and Table~\ref{tab:matrix} gives each variant. The six control variants preserve the decision in every condition. No edit changes the decision when no original read has been saved. With all three reads saved, reversed dispatch, rotated dispatch, and the inserted read produce incorrect decisions under plain results. With only A saved, reversal and rotation each duplicate A's high score into another target's position. The local consumer consequently selects A and one additional target.

The identity-aware consumer repairs the complete reverse and rotate permutations. In the partial cases, it instead sees missing or duplicated identities and refuses to produce a decision. It also rejects the inserted-read case when all original reads are cached. Thus, validation prevents the observed wrong decisions but does not always provide a successful continuation.

Renaming the decorated task produces the correct output while repeating all three reads when they were already saved. Reversing only the wait order is safe on these fixtures, because the original dispatch positions remain intact. All six original-version-routing controls complete correctly, using cached work where available and performing only unfinished original reads.

\begin{table}[t]
\caption{All 60 decision outcomes. Cells list plain values / IDs + check. C = correct, W = wrong, B = blocked. Task renaming also reruns all saved reads.}
\label{tab:matrix}
\centering\small
\setlength{\tabcolsep}{5pt}
\begin{tabular}{@{}lccc@{}}
\toprule
& \multicolumn{3}{c}{Reads saved before the update}\\
\cmidrule(l){2-4}
Code variant & None & Only A & All three\\
\midrule
Unchanged & C/C & C/C & C/C \\
Comment only & C/C & C/C & C/C \\
Rename local variable & C/C & C/C & C/C \\
Extract plain helper & C/C & C/C & C/C \\
Reverse dispatch & C/C & W/B & W/C \\
Rotate dispatch & C/C & W/B & W/C \\
Wait serially & C/C & C/C & C/C \\
Reverse wait order & C/C & C/C & C/C \\
Insert unused read & C/C & C/C & W/B \\
Rename task & C/C & C/C & C/C \\
\bottomrule
\end{tabular}

\end{table}

\section{Related Work}
Stateful stream processors also restore saved state into changed computations. Flink supports recovery and version management through distributed snapshots \citep{flink-state}, and Structured Streaming supports query restarts with updated application code \citep{spark-system}.

Flink savepoints map operator identities to state. Its documentation recommends explicit operator IDs because generated IDs depend on program structure \citep{flink-savepoints}. Spark restricts changes between checkpoint restarts and requires compatible state schemas \citep{spark-recovery}. Our agent cases distinguish the identity used to recover work from an identifier attached afterward. Open Deep Research selects the recovered content before supplying the current caller ID, so checking that final identifier misses the error.

Temporal requires workflow code to reproduce a compatible command sequence and documents patching and versioning approaches \citep{temporal}. LangGraph describes positional matching, unsafe task-order changes, and routing new work to a separate version \citep{langgraph-compat}. Our study traces the application-level consequences of these established compatibility rules, including incorrect associations that remain hidden behind valid caller identifiers.

\emph{Resume Means Resume} defines and measures a cross-framework contract for checkpoint, interrupt, and resume behavior, including repeated effects and prefix continuation \citep{resume}. It explicitly excludes cross-version checkpoint-migration validity from its scope. We hold the runtime fixed and change application code, then compare old and new saved progress.

\emph{Chronicle} records model and tool boundaries and selectively executes updated code to test a fix against a recorded incident \citep{chronicle}. Its per-name call-count check explicitly misses reorderings that preserve those counts. We examine continuation through the workflow framework's own saved state and compare result associations, consumer inputs, and repeated work against fresh and same-version controls.

Zheng et al. give an exact checker for checkpoint, fork, restore, and merge operations under execution and authorization constraints \citep{execution-edits}. Their formal execution edits concern changes to an execution's structure. We instead change application code and measure how it consumes existing checkpoints in published patterns and research workflows.

\section{Deployment Implications and Limitations}
\subsection{Choosing what to test before an update}
Routing saved work to its original code succeeds in every tested control without forcing a fresh restart. It offers a baseline when old code can be retained. The application repair also permits changed dispatch code to finish from an old checkpoint when the original topic survives in child state. The diagnostic consumer stops instead when required result identities are missing or duplicated, leaving the workflow unfinished.

The application repair identifies a specific boundary to check: where a parent converts recovered child state into a result for a current request. Validation belongs before the parent attaches the current caller's ID. Comparing IDs only after that assignment checks the new label, not the source of the recovered content. The repair assumes truthful, unchanged topic provenance. It cannot detect incorrect research already stored under a matching topic or undo a side effect performed within a child.

Update tests should include partial progress, since complete and incomplete batches can behave differently. They should record the next consumer's input and the work executed during recovery alongside the final answer. Repeated work can be expensive even when the output is unchanged. Whether repetition also duplicates an external effect depends on the tool's idempotency contract, which these read-only fixtures do not test.

\subsection{Scope}
The study isolates how the runtime launches work and reuses saved results by holding inputs and external responses fixed. The 60 diagnostic cases share one request structure. The 36 application conditions cover dispatch order and partial completion within one three-topic workflow, and both applications generate research reports. These counts describe coverage of selected conditions, not independent applications. Live-model answer quality and the frequency of these errors in deployed systems remain unmeasured. The two applications also differ in API and runtime version, so their contrast alone cannot isolate the effect of identity placement.

The edits and interruption points are selected interventions. Recovery under concurrent deployments or with other checkpoint backends may behave differently. The routing control does not implement a production version-routing service. Both the URL check and topic repair assume unique requests and a fixed external world. Repeated requests with different parameters, or resources that change over time, need richer identities and freshness checks.

\section{Conclusion}
Fresh-run equivalence does not ensure correct continuation from old state. Open Deep Research can attach a valid caller ID to another topic's saved research. Retaining and validating the topic already present in child state repairs all tested dispatch permutations across partial-completion patterns, without repeating completed work. Update tests can expose this failure by resuming old checkpoints and checking which request receives each saved result, alongside the next model input and executed work.

\section*{Artifact Availability}
Replication code and recorded results are available anonymously at \publiclink{https://anonymous.4open.science/r/checkpoint-resume-reproduction-3F7E/}{\url{https://anonymous.4open.science/r/checkpoint-resume-reproduction-3F7E/}}. The package includes pinned dependencies, source-download instructions with hash checks, and a CPU-only runner that regenerates native checkpoints and execution traces without model inference.

\noindent\textbf{Disclosure of Generative AI Use:} OpenAI GPT-5.6 (ChatGPT) and Anthropic Claude Opus 5.5 assisted with clarity and wording of selected abstract, experimental design, and results text. OpenAI GPT-6.1 Sol and GPT-6.1 Terra (Codex CLI) assisted with figure plotting code and parts of the implementation and data analysis scripts.

\bibliography{references}
\end{document}